\documentclass[10pt,twocolumn]{article}

\usepackage[a4paper,margin=1.6cm]{geometry}

\usepackage{microtype}
\DisableLigatures{encoding = *, family = *}

\usepackage{graphicx}
\usepackage{epsfig}
\usepackage{caption}
\usepackage{subcaption}
\usepackage{hyperref}
\usepackage{url}
\usepackage{amssymb}
\usepackage{amsmath}

\usepackage[numbers,sort&compress]{natbib}

\title{
\textbf{From single junctions to networks: margination of rigid particles in blood flow in a low-cost biomimetic microvascular network-on-a-chip}
}

\author{
Mehdi Abbasi$^{1,*}$,
Marc Leonetti$^{1,\dagger}$\\[0.4em]
\small
$^{1}$ Aix Marseille Univ, CNRS, CINaM,
Turing Centre for Living Systems, Marseille, France\\[0.5em]
$^{*}$ Corresponding author: \texttt{mehdi1abbasi@gmail.com}\\
$^{\dagger}$ Corresponding author: \texttt{marc.leonetti@univ-amu.fr}
}

\date{}

\begin{document}

\twocolumn[
\maketitle
\vspace{-1.5em}
]


\begin{abstract}
Margination---the lateral migration of particles toward vessel walls---governs the transport of circulating cells and drug carriers in the microcirculation, yet most microfluidic studies remain limited to single straight channels with rectangular cross section that lack the geometry and the connected topology of real vascular networks. Here, we present a low-cost biomimetic microfluidic platform with rounded cross-sections that combines a diverging arteriolar network and a converging venular network with physiological junction spacing. We integrated tunable multispectral illumination with a YOLO-based deep learning model for automated particle tracking, enabling us to quantify rigid particle margination in red blood cell suspensions across reservoir hematocrits from $5\,\%$ to $40\,\%$.  We find that margination develops non-uniformly across the network: the margination index increases monotonically along successive arteriolar bifurcations but drops at each venular confluence, where streamline mixing resets the cell-free layer. Velocity analysis reveals that near-wall and centreline particle speeds respond differently to hematocrit depending on local branch geometry, with the velocity ratio $V_c/V_w$ decreasing from ${\sim}4$ to ${\sim}1.5$ as hematocrit rises.  Optimal margination occurs at an intermediate hematocrit of approximately $20\,\%$, reflecting a competition between steric expulsion from the red blood cell core and viscous damping at high cell concentrations.  These results demonstrate that network topology modulates margination in ways that single-channel models cannot capture, with implications for the design of particulate drug carriers and the interpretation of cell transport \textit{in~vivo}.
\end{abstract}



\section{Introduction}
At the microvascular scale, red blood cells (RBCs) do more than transport oxygen \cite{jensen2009dual, wang1993effect}. Their membrane, a lipid bilayer supported by a protein cytoskeleton, is highly deformable but resists changes in surface area\cite{tomaiuolo2009red, wan2011red}. This allows RBCs to change shape as they flow through small vessels, and it strongly influences their motion and their interactions with the vessel wall and with neighbouring cells. Under flow, healthy RBCs migrate toward the vessel centre and form a cell-free layer (CFL) near the wall \cite{fahraeus1931,secomb2017}. In contrast, platelets, leukocytes, and some rigid particles can become enriched near the wall relative to the RBC-rich core. This redistribution is known as ``margination'' \cite{muller2016understanding, tangelder1985distribution, nobis1985radial}. Its extent depends on hematocrit (Ht), flow conditions, the properties of the cells or particles, and the vessel geometry \cite{muller2016understanding,kumar2012mechanism}. Margination has also been reported for RBCs with altered shape or deformability, such as sickle cells and malaria-infected RBCs \cite{claveria2021vitro,hou2010deformability,cheng2023marginated}, and circulating tumour cells (CTCs) may marginate when their size and deformability differ from those of RBCs \cite{wang2021margination, king2015physical}. These processes affect the transport of blood cells and drug-carrying particles, with consequences for hemostasis, inflammation, and drug delivery \cite{dewhirst2017transport}.

From a physical point of view, margination results from a balance between two effects. Deformability-induced lift pushes RBCs toward the channel centre, while RBC--particle collisions and hydrodynamic interactions cause lateral drift and dispersion of the particles. This balance does not always produce a higher particle concentration at the wall; strong margination depends on the relative properties of the cells and particles, the flow, and the channel geometry \cite{muller2016understanding,kumar2012mechanism}. Three-dimensional tracking of platelet-sized particles showed that near-wall accumulation can occur through rapid, discontinuous interactions with RBCs \cite{coutinho2023experimental}. Experiments and simulations with artificially stiffened RBCs revealed geometry-dependent distributions, with central and corner peaks and a non-monotonic dependence on flow rate and hematocrit \cite{chachanidze2024margination}. In that case, particles focused near the corners of the cross section rather than marginating uniformly along the whole circumference. This shows that the sharp corners of rectangular channels can bias margination and may not represent real vessels.

Vessel geometry affects margination in other ways as well. Tortuosity enhances the margination of CTCs in microvessels \cite{kazempour2024margination}. Branching also changes particle distribution: studies of confluences reported centreward redistribution or a transient central band of particles \cite{bacher2018antimargination}, whereas experiments in an arteriole-sized bifurcation linked sidewall margination to the RBC-to-particle volume ratio \cite{noguchi2023margination}. In a two-dimensional microfluidic bifurcation, Li et al. \cite{li2026blood} found that margination depends on hematocrit and particle concentration, and that the upstream position of a particle strongly determines how particles partition between the daughter branches. Understanding these mechanisms is useful for microfluidic cell sorting and for vascular drug carriers. For such carriers, near-wall transport increases the chance of endothelial contact, but it does not by itself ensure adhesion or delivery into tissue \cite{hou2010deformability,dewhirst2017transport}.

In vivo, the microcirculation is not a single straight vessel or a channel with a rectangular section, as in many previous studies. It is a connected network of tortuous, elastic, and irregular vessels with short segments, where bifurcations and junctions are typically only about 0.5--1~mm apart \cite{gompper2016modeling, pries2025blood}. Arterioles branch into vessels that supply capillary beds, and venules collect the blood downstream. At bifurcations, RBCs and particles partition between the daughter branches, and at confluences, streams with different cell and particle distributions merge. As a result, the particle distribution in a given branch depends on both the local junction and the flow arriving from upstream. Although individual bifurcations and confluences have been studied, these results alone do not show how margination evolves across a connected network, where the effects of successive junctions accumulate.

In this work, we address this gap using a low-cost biomimetic microfluidic platform that reproduces the connected topology of the microvascular network. Instead of a single straight channel, the device contains a diverging arteriolar network followed by a converging venular network, with junction spacing comparable to that in vivo. To better mimic physiological vessels, the channels have a rounded cross-section, which avoids the sharp corners of conventional rectangular microchannels. We studied the margination of rigid particles suspended in RBC solutions at hematocrit levels from 5\% to 40\%. To keep the particles clearly visible in bright-field imaging even at high hematocrit, we used a CoolLED pE-300white illumination controller and tuned the intensity of its individual wavelength channels. We then automated the image analysis by training a YOLO-based deep learning model to detect the particles, which were tracked with Trackpy. Together, the network-like geometry, the tunable illumination, and the automated detection and tracking pipeline allow us to systematically examine how particle margination develops across a connected network of bifurcations and confluences. Our results reveal that margination develops non-uniformly across the
network: in diverging arteriolar branches the particle margination grows monotonically with successive bifurcations, while converging venular confluences act as hydrodynamic reset points that temporarily remix marginated particles into the core. We further show that near-wall and centreline particle velocities respond differently to hematocrit depending on local branch geometry, and that optimal margination occurs at an intermediate hematocrit of approximately $20\,\%$, highlighting a competition between steric expulsion from the RBC-rich core and viscous suppression of lateral fluctuations at high cell concentrations.

\section{Materials and methods}
\subsection{Microfluidic fabrication}

\begin{figure}[htbp]
 \centering
 \includegraphics[height=8cm]{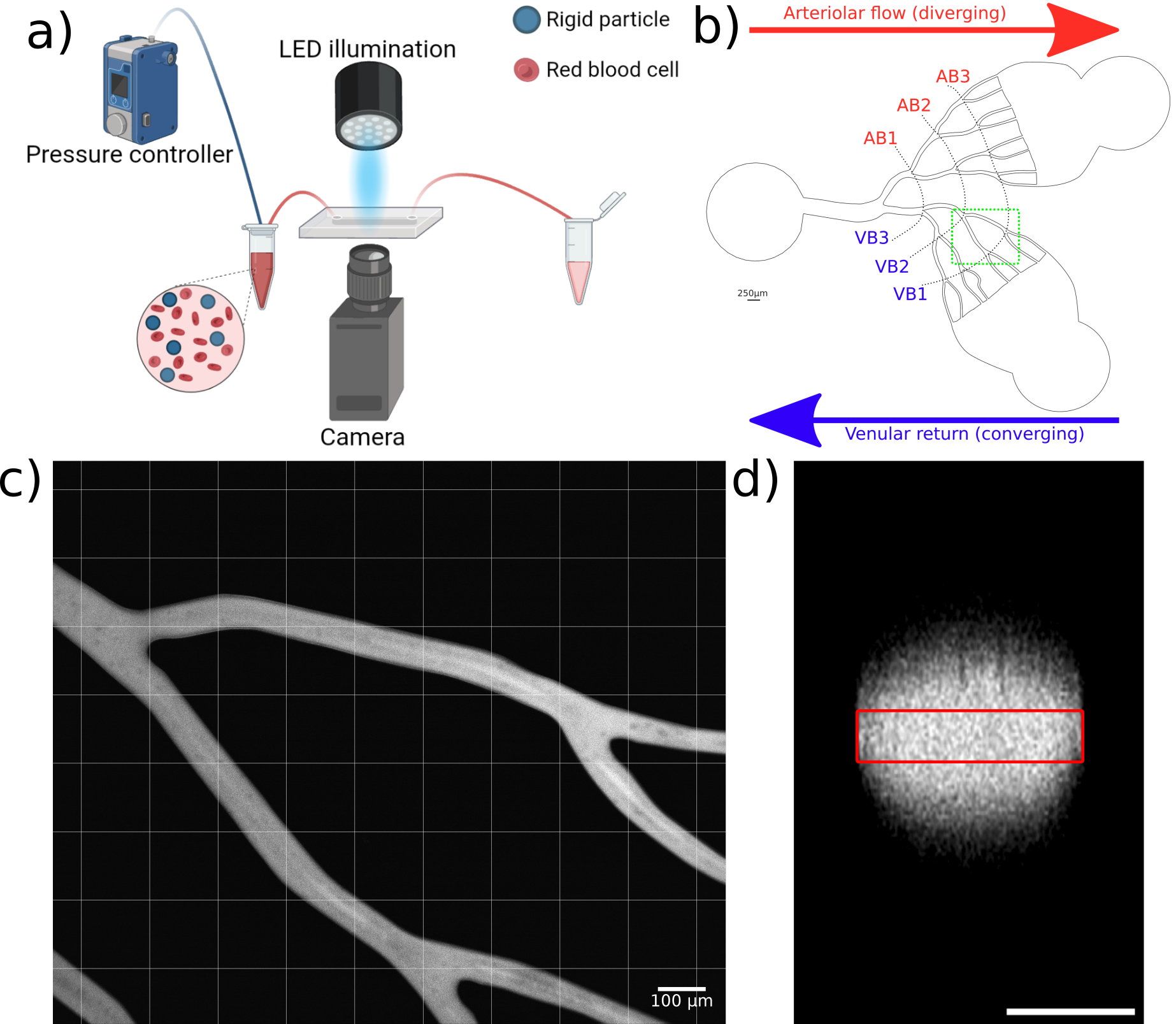}
 \caption{Experimental setup and confocal imaging planes of the branched network. (a) Schematic of the pressure-controlled imaging setup, including LED illumination and camera; the suspension is illustrated with red blood cells and rigid particles. (b) Network schematic showing the diverging arteriolar pathway (AB1–AB3; red arrow) and converging venular return (VB1–VB3; blue arrow). The dashed outline indicates the network region shown in (c). Scale bar, 250 µm. (c) Fluorescent image of the selected network region in the XY plane, with grid overlay. Scale bar, 100 µm. (d) Confocal YZ-plane cross-section reconstructed from a Z-stack. The red rectangle marks the focal-plane region used for image acquisition.}
 \label{fg1}
\end{figure}

The chip was fabricated using conventional soft lithography technique\cite{xia1998soft}. The network-on-chip design was adapted from the microvascular network of the cat mesentery \cite{balogh2018analysis}. We modified the original geometry using Inkscape to add inlets and outlets and to set the channel widths as shown in (Fig.~\ref{fg1}b). The flow direction determines which part of the microcirculation the device mimics. When the suspension is injected from right to left, the network acts as a converging venular network. When it is injected from left to right, it acts as a diverging arteriolar network (Fig.~\ref{fg1}b). The patterns were transferred to a 3-inch (100) silicon wafer using photolithography in a clean room facility PLANETE (CT-PACA Micro- and Nanofabrication Platform, Marseille, France) with a $\mu$MLA laser writer (Heidelberg Instruments). We optimized the process using SU-8 2100 negative photoresist (Kayaku Advanced Materials) to obtain a final channel height of $80 \pm 2~\mu\mathrm{m}$. The height of the fabricated structures was measured using a profilometer (KLA Tencor P7). The mold was then placed in a petri dish and filled with polydimethylsiloxane (PDMS) (Sylgard 184, Dow Corning), prepared following the manufacturer's procedure (1:10 elastomer base:curing agent). The PDMS was degassed in a vacuum chamber and baked at 65°C for 2 h. The cured PDMS piece was then peeled from the mold, and inlet/outlet holes were punched using Rapid-Core Microfluidic Punches (OD = 0.2 mm). The PDMS piece and cover glass were cleaned using a plasma air cleaner, then bonded and placed at 65°C for 2 h to enhance bonding. At this stage, the fabricated microfluidic channels have a rectangular cross-section. We optimized an in situ process to transform the cross-section from rectangular to rounded using a liquid PDMS/air bubble injection technique \cite{fiddes2010circular, yang2011traffic, abdelgawad2011fast}. To complete the microlfuidic device we connect 30cm of Tygon ND 100-80 Tubing (ID x OD: 0.51 x 1.52 mm) to each hole. Using pressure controller from Fluigent (Flow EZ: LU-FEZ-7000) we injected a solution of PDMS and heptan (1:4) from the left side at 400mbars, once the solution arrive to the end of the channels in the right side we stop the flow, we placed the microfluidic device on hot plat for 45s at 85°C. Immediately after removing the device from the hot plate we inject nitrogen gas from the right side at 700mbars for 5min. After removing incurred PDMS, the device is place in the oven for 2h at 65°C to fully cure the deposited PDMS coating. When a viscous liquid flows through a channel, some liquid remains on the channel walls due to viscosity. At the microscale, inertial forces are less significant than other forces, including surface forces that affect a liquid coating. Surface forces stabilize a cylindrical liquid-gaz interface coating a microchannel. Coating and baking PDMS-coated microchannel devices while flushing air through the microchannel creates a permanent circular coating inside the microchannel.

To assess the channel cross-section, we filled the microchannels with a fluorescent solution and imaged them using a Leica Mica Microhub confocal microscope (Leica Microsystems, Germany). Z-stacks were collected at several locations in the device. Figure~\ref{fg1}c shows an XY-plane image of the selected network region. We used ImageJ to reslice the z-stacks and obtain YZ-plane cross-sections; a representative cross-section is shown in Fig.~\ref{fg1}d. These images were used to confirm the rounded channel profile.

\subsection{Blood simple preparation}

All blood samples were obtained from a collection of human samples that complies with the Etablissement Français du Sang (EFS)-Provence-Alpes-Côte d'Azur (PACA) ethics committee and is accredited by the Ministry of Education and Research under the reference n°DC-2023-6046 and used in accordance with institutional and ethical guidelines (EFS, No: SPV 287,951). The blood samples were used within the day of collection. The K2EDTA blood tube content is transferred to 2mL eppendorf, the separation of RBC from plasma is performed using tabletop centrifuges (MiniSpin, Eppendorf). The blood eppendorf tube is centrifuged at 5000 rcf for 3min. The supernatant was removed with a pipette and fresh PBS solution (tablet diluted in 200ml of deionized pure water, P4417 from Sigma Aldrich) was added, the procedure was repeated twice. In this study, we use rigid \(10~\mu\mathrm{m}\) polystyrene microspheres (PS07N, CliniSciences) as controlled probes of particle margination in RBC suspensions. Their defined size and rigidity facilitate optical tracking and help isolate the effects of RBC interactions and network geometry; similar beads have been used in vascular transport studies \cite{gentile2008margination,charoenphol2012particle}. Although their size overlaps with that of some leukocytes and CTCs, they do not reproduce cell deformability or surface properties and are larger than platelet-sized tracers. They therefore model rigid microparticles, not biological cells or drugs, and may inform the transport of some larger microparticle carriers \cite{chen2018size,coutinho2023experimental}. We fix the concentration of rigid particle in all the expeirments by mixing rigid particle with PBS solution, and we vary only the hematocarit (from 5\% to 40 \%) by adding the washed RBCs to the solution.

\begin{figure}[htbp]
\centering
\includegraphics[height=12cm]{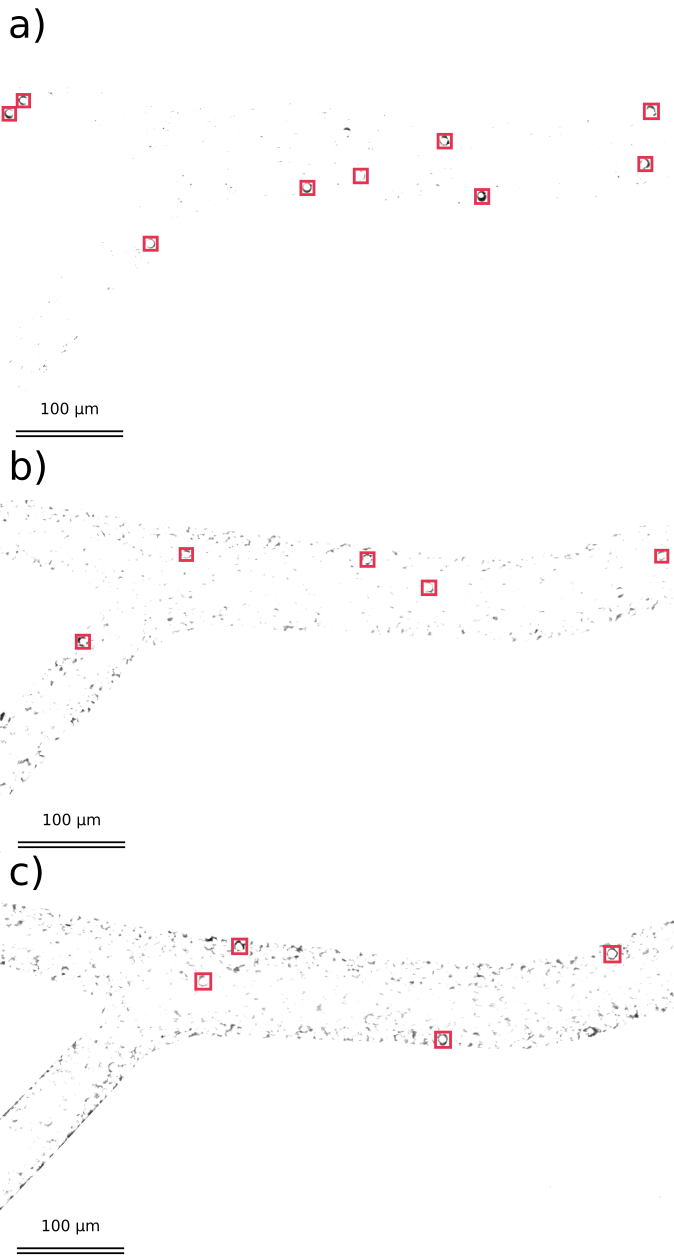}
\caption{Representative images of the microvascular network at (a) \(H_\mathrm{t}=5\%\), (b) \(H_\mathrm{t}=20\%\), and (c) \(H_\mathrm{t}=40\%\). Illumination settings were adjusted at each Ht to maintain visibility of the rigid particles; the corresponding controller settings are listed in Table~\ref{tab1}. Because illumination varied, image brightness should not be compared quantitatively across panels.}
 \label{fg2}
\end{figure}

\begin{table}[htbp]
\small
  \caption{\ CoolLED pE-300white controller output settings (\%) used at each hematocrit (Ht). Values are controller readouts, not irradiance measured at the sample plane.}
  \label{tab1}
  \begin{tabular*}{0.48\textwidth}{@{\extracolsep{\fill}}lllll}
    \hline
Ht (\%) & 1UV setting (\%) & 2B setting (\%) & 3GR setting (\%) \\
    \hline
        5  & 23 & 0 & 2 \\
        10 & 26 & 0 & 2 \\
        15 & 30 & 0 & 3 \\
        20 & 70 & 0 & 3 \\
        30 & 20 & 0 & 4 \\
        40 & 0  & 0 & 6 \\
    \hline
  \end{tabular*}
\end{table}

\subsection{Experimental plateform and imaging}
The microfluidic device was placed on the stage of an inverted microscope (IX73, Nikon) equipped with a CoolLED pE-300\textsuperscript{white} illumination source, which allows independent control of its three LED channels. As Ht increased, absorption by haemoglobin and scattering by RBCs attenuated the optical signal and reduced particle contrast \cite{meinke2007empirical,wang2022microfluidic}. We therefore adjusted the channel settings at each Ht to maintain sufficient particle visibility. The percentages in Table~\ref{tab1} are controller readouts, not irradiance measurements at the sample plane. For routine flow imaging, this camera-based widefield arrangement was more practical than point-scanning confocal microscopy: it captures the full field of view in a single exposure and uses a simpler, generally lower-cost setup. Confocal imaging provides optical sectioning, which was not required for these in-plane particle images; it was used separately to examine the channel cross-section \cite{combs2017fluorescence}. For particle imaging, we used a 20$\times$/0.85 oil-immersion UPlanSApo objective (UPLSAPO20XO, FN 26.5, Olympus). 
The high numerical aperture gives a shallow depth of field—on the order of a few micrometres under visible-light conditions, although the exact value depends on the optical setup. 
The images are acquired using high-speed camera (MiniUX 100, Photron). The shutter speed depend on the velocity of particles. For example : at 5mbars we fixed the frame rate to 2000fps at full resolution. Microfluidic device is connected to pressure controller (Flow EZ: LU-FEZ-0O69, fluigent) which offers accuracy of 0.1725mbars.

\subsection{AI-assisted particle detection and trajectory tracking}

Because hematocrit-dependent changes in contrast and the RBC background can complicate particle localization, we treated detection and tracking as separate tasks. A supervised YOLO11m detector \cite{allan_2025_16089574} was used to locate particles in each frame, while Trackpy's adaptive nearest-velocity linker \cite{10204762} connected detections across frames using motion continuity and the expected flow direction. The image dataset comprised 451 annotated images, partitioned into 338 training, 67 validation, and 46 test images. Particle detection was performed using an Ultralytics YOLO11m object detector initialized from the \texttt{yolo11m.pt} checkpoint and fine-tuned for 200 epochs. Training used an input size of 1280 pixels, a batch size of 8, and the AdamW optimizer with an initial learning rate of \(10^{-3}\), weight decay of \(5\times10^{-4}\), and cosine learning-rate decay. Augmentation settings included mosaic, scale variation, horizontal and vertical flips, rotations, and copy--paste; mosaic was disabled during the final 25 epochs. Mixed-precision training was disabled. Training was performed on ADASTRA hosted by the CINES using Ultralytics 8.4.155, Python 3.12.1, and PyTorch 2.6.0+cu124 on an NVIDIA L40 GPU.

On the validation set, which contained 369 annotated particle instances, the Ultralytics evaluation reported a precision of 0.909, recall of 0.905, mAP@0.5 of 0.957, and mAP@0.5:0.95 of 0.609. The separate 46-image test split was reserved for final evaluation. YOLO11m was selected for frame-wise detection because it could learn particle appearance from annotated images, an advantage for images with hematocrit-dependent changes in contrast and RBC background. Trackpy was used for the subsequent temporal association of detected positions, rather than as the primary detector. At inference, detections below a confidence threshold of 0.20 were excluded, and each particle position was defined as the midpoint of its predicted bounding box.

\begin{figure}[htbp]
\centering
\includegraphics[height=12cm]{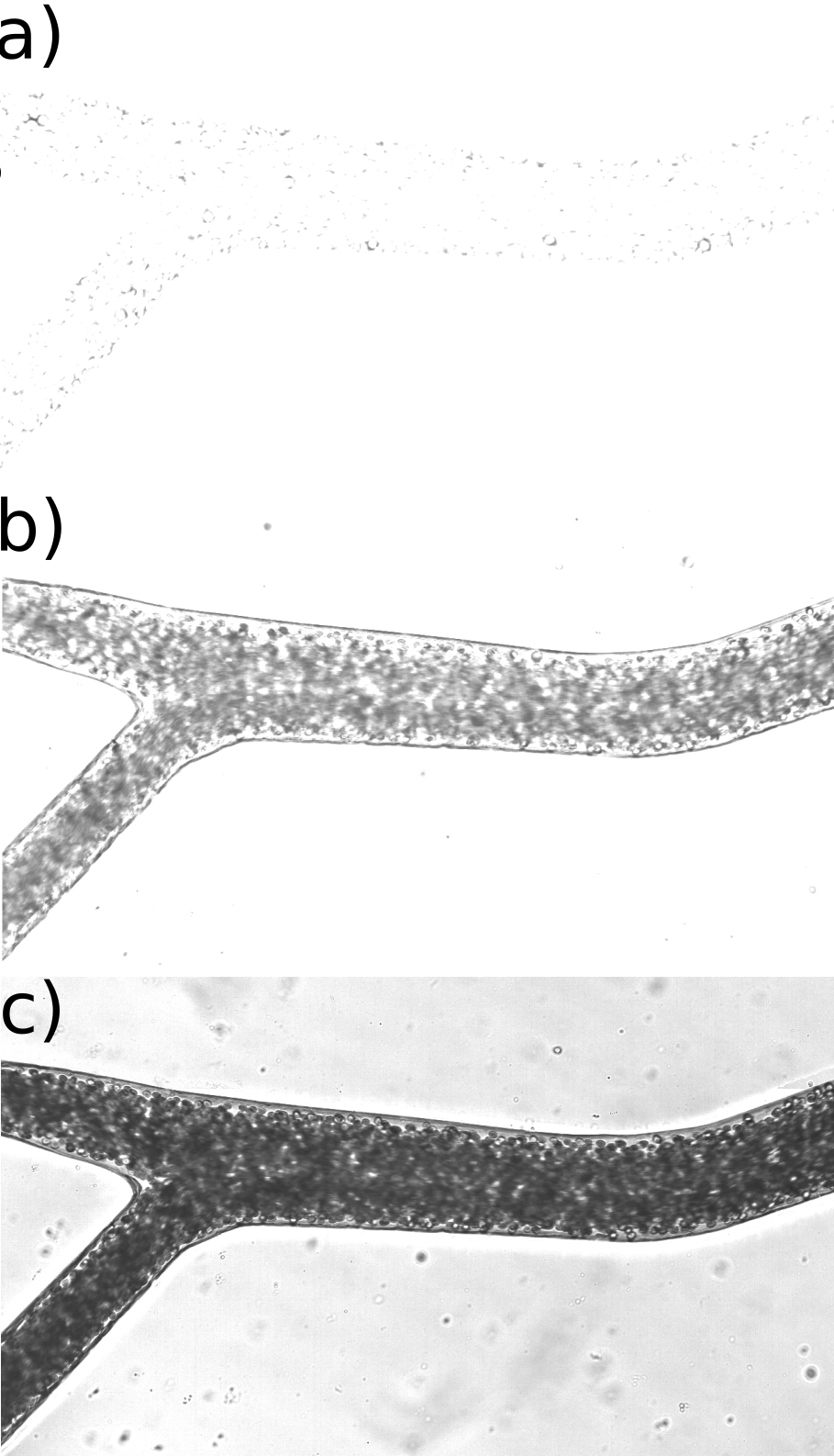}
\caption{Representative images acquired using the CoolLED pE-300white with channel settings of (a) \((70\%,\,0\%,\,3\%)\), (b) \((70\%,\,0\%,\,1\%)\), and (c) \((80\%,\,0\%,\,0\%)\). The values are controller readouts for the three channels, not irradiance measurements at the sample plane.}
 \label{fg3}
\end{figure}

\begin{table}[htbp]
\small
  \caption{\ Detection performance of trained YOLO model}
  \label{tab2}
  \begin{tabular*}{0.48\textwidth}{@{\extracolsep{\fill}}ll}
    \hline
Validation metric & Value \\
    \hline
        Images  & 67  \\
        Annotated particle instances & 369  \\
        Precision & 0.909  \\
        Recall & 0.905  \\
        mAP@0.5 & 0.957  \\
        mAP@0.5:0.95 & 0.609   \\
    \hline
  \end{tabular*}
\end{table}

Detections were linked in the \(XY\) plane using Trackpy's nearest-velocity predictor with adaptive subnet linking. The expected horizontal flow direction was specified for each network configuration: left-to-right for the art configuration and right-to-left for the ven configuration. With the default settings, the search range was 30 pixels, the adaptive stop distance was 10 pixels, the adaptive step factor was 0.90, and memory was set to zero, preventing links across a missed saved frame. Proposed links were checked against the segmented channel lumen and rejected if they crossed a visible wall, switched branches outside the junction, showed substantial motion against the specified flow direction, or were ambiguous with an alternative detection. Trajectories were split at rejected links; fragments containing at least five detections were used for subsequent velocity analysis. Frame times were obtained from camera timestamps when available, or otherwise inferred from the nominal frame rate and frame-skipping interval. Trajectory reconstruction was performed in \(XY\).

\section{Results and discussion}

\begin{figure}[htbp]
\centering
\includegraphics[height=8.85cm]{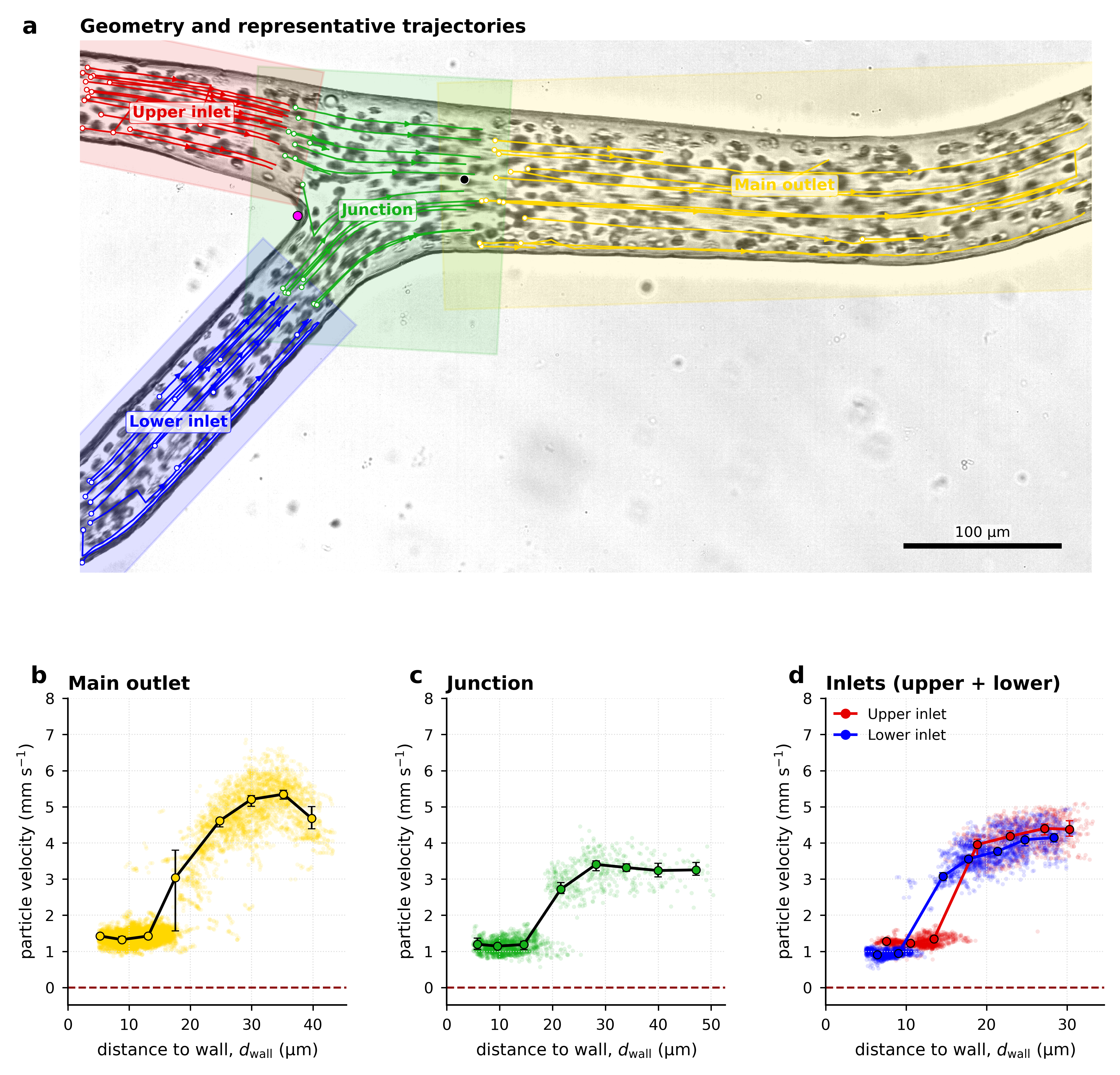}
\caption{Local velocity profiles of rigid tracer particles in a confluent red-blood-cell suspension flow. (a) Geometry and representative particle trajectories in the upper inlet, lower inlet, junction and main outlet. (b--d) Particle velocity versus distance to the nearest wall for the main outlet (b), the junction (c), and the upper and lower inlets (d). Symbols are median velocities per wall-distance bin; vertical bars are bootstrap \(95\%\) confidence intervals.}
 \label{fg4}
\end{figure}

To connect the local kinematics to the margination of rigid particles in RBC flow through a network, we do not reduce each experiment to a single mean velocity. We track particles in the region of interest of Fig.~\ref{fg3}, link their detections from frame to frame, and project the frame-to-frame displacement onto the axis of the branch. We first focus on VB1 to understand how the margination and particle kinematics behave around confluent point. We then divide the geometry into the upper inlet, lower inlet, junction and main outlet, because the velocity field is not the same in these branches: the two inlets feed the confluence, the junction redistributes the two streams, and the main outlet carries the merged flow. For each region we plot particle velocity against the distance to the nearest wall, \(d_{\mathrm{wall}}\) (Fig.~\ref{fg4}b--d), and extract a near-wall velocity \(V_w\) from particles within \(12\,\mu\mathrm{m}\) of the wall and a centreline velocity \(V_c\) from the channel core. These two velocities are the quantities used later to test how hematocrit \(Ht\) and driving pressure \(\Delta P\) modify the local velocity field. Here \(Ht\) is the reservoir hematocrit of the suspension prepared in the tube, not the actual hematocrit inside the channel. Due to the Fåhræus effect and plasma skimming at bifurcations, the actual local hematocrit inside individual microchannels varies from this feed value \cite{pries1996,barbee1971fahraeus,farina2023theoretical}.

The three bottom panels in (Fig.~\ref{fg4}) share the same behavior. Close to the wall the velocity is low, about \(1\)--\(1.5\,\mathrm{mm\,s^{-1}}\), it rises steeply between roughly \(15\) and \(25\,\mu\mathrm{m}\), and then levels off in the channel core. This is the signature of a blood-like suspension: RBCs concentrate in the core, a cell-free layer forms near the wall, and the shear-thinning behavior of blood allows the core to move almost as a plug \cite{pries1996,secomb2017,fedosov2010}. Rigid particles are therefore slow in the thin wall layer and fast in the center, establishing a strong kinematic segregation between the central core and the wall layer.

The velocity profile in junction (Fig.~\ref{fg4}c) is the flattest profile compared to other regions. Its core velocity is only about \(3.3\,\mathrm{mm\,s^{-1}}\), and the profile remains almost flat from \(d_{\mathrm{wall}}\approx25\) to \(45\,\mu\mathrm{m}\). This is expected because the two inlet streams meet and redistribute there. The confluence is short, so the near-wall layer and the velocity profile cannot fully re-establish themselves before the flow leaves the junction; the branch therefore keeps a flat, poorly developed core instead of a rounded Poiseuille maximum \cite{fedosov2010,saadatmand2011}.

\begin{figure*}[t]
\centering
\includegraphics[height=12cm]{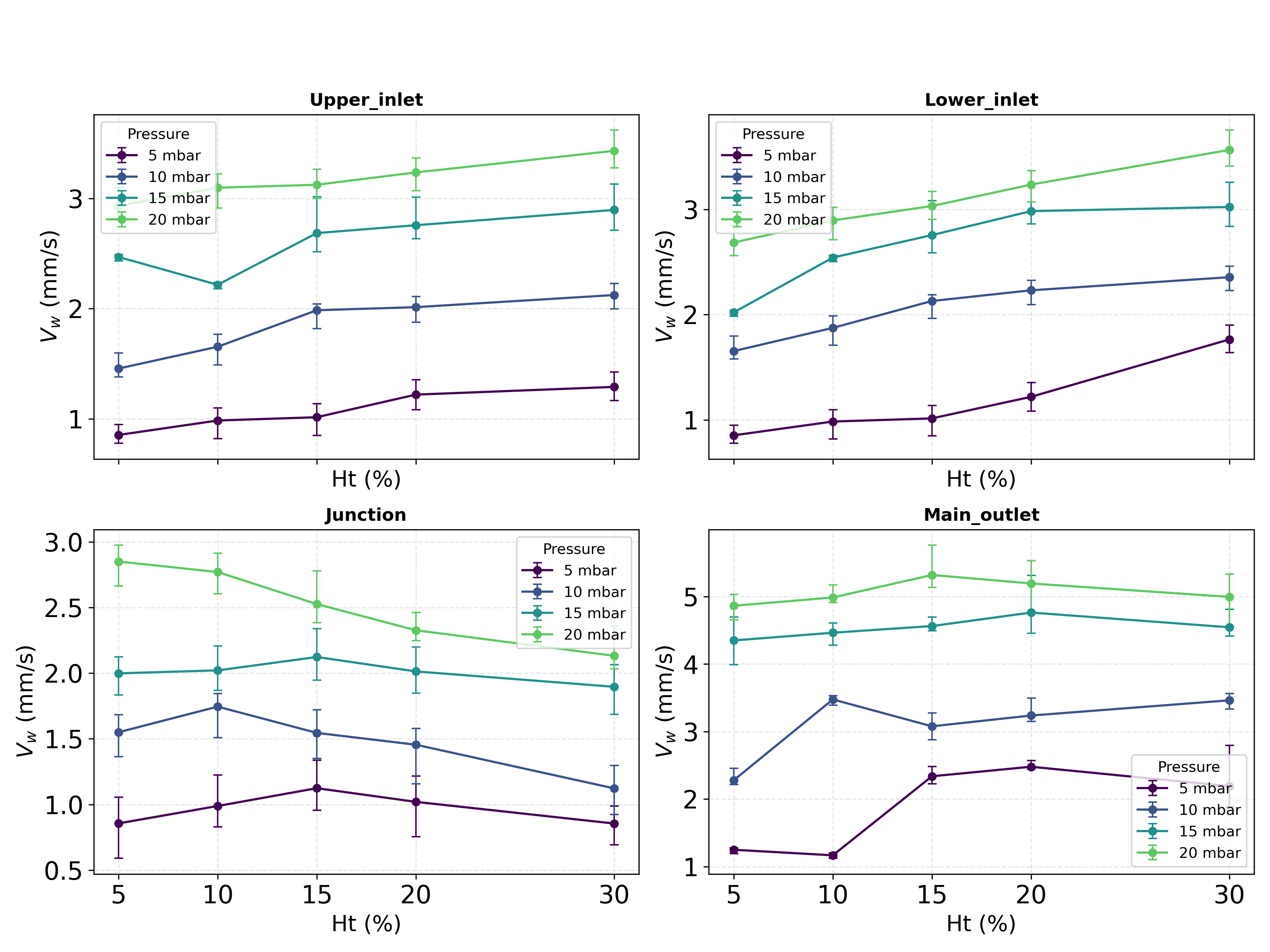}
\caption{Near-wall particle velocity ($V_w$) dynamics across the confluent unit VB1.}
 \label{fg6}
\end{figure*}

In the inlets (Fig.~\ref{fg4}d), the velocity increases away from the wall and then becomes roughly flat at about \(4.2\,\mathrm{mm\,s^{-1}}\). The upper and lower inlets reach this plateau at different \(d_{\mathrm{wall}}\), because their local widths differ, and they should be compared at the same \(d_{\mathrm{wall}}/R\) rather than at the same absolute wall distance. The flat core again reflects the RBC-rich central region and the cell-free layer near the wall \cite{bugliarello1963,lima2006,pries1996,secomb2017}.

The velocity in the main outlet (Fig.~\ref{fg4}b) represents the most curved profile. The velocity rises to about \(5.5\,\mathrm{mm\,s^{-1}}\) at \(d_{\mathrm{wall}}\approx30\)--\(35\,\mu\mathrm{m}\), then decreases slightly to about \(4.5\,\mathrm{mm\,s^{-1}}\) in the last bin. This last-bin behavior should be read together with the fact that the flow in the outlet is not yet fully developed and that the two inlet streams have just merged. Some particles that occupied the center of an inlet stream still carried the lower inlet-center velocity; after entering the outlet core they begin to accelerate toward the fully developed maximum. The slight decrease is therefore associated with the relaxation and merging of the two flows rather than with a fully established outlet profile, consistent with the sensitivity of particle motion to the local flow history in bifurcating geometries \cite{doyeux2011,kaliviotis2017}. The vertical bars in Fig.~\ref{fg4}b--d are error bars indicate 95\% confidence intervals obtained by resampling the median velocity in each bin (omitting bins with under eight fragments). They quantify the uncertainty of the median trend rather than the individual particle dispersion.

\begin{figure*}[t]
\centering
\includegraphics[height=12cm]{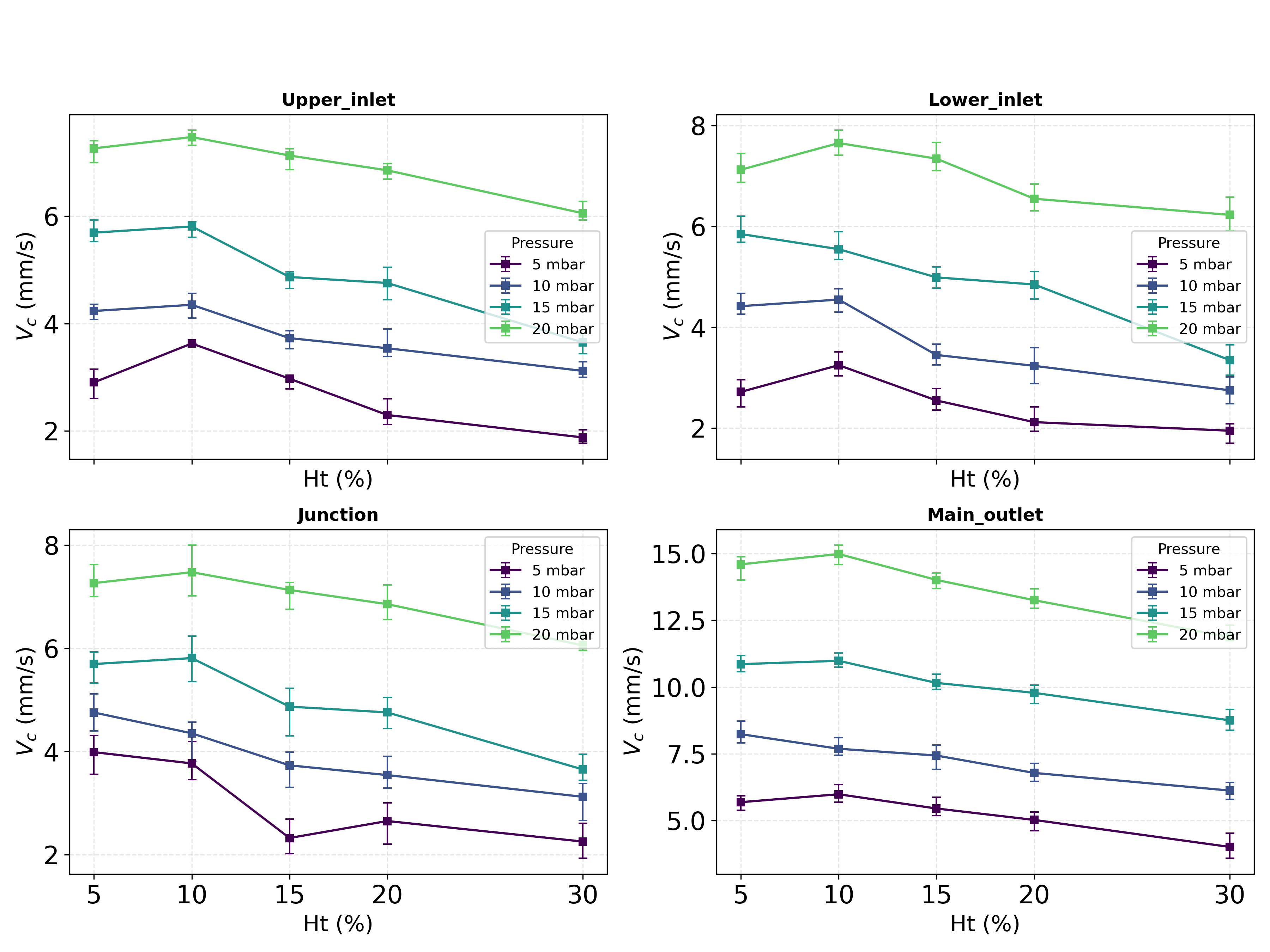}
\caption{Centerline particle velocity ($V_c$) response to hematocrit and pressure in VB1.}
 \label{fg5}
\end{figure*}

To evaluate how flow conditions control local near-wall transport, we examine the median near-wall particle velocity, $V_w$ (measured within $d_{\mathrm{wall}} \le 10\,\mu\mathrm{m}$), across the four regions (see (Fig.~\ref{fg4}.a)) as a function of reservoir hematocrit ($Ht = 5\%$--$30\%$) and driving pressure ($\Delta P = 5$--$20\,\mathrm{mbar}$) (Fig.~\ref{fg5}). Generally, increasing the driving pressure $\Delta P$ systematically elevates $V_w$ across all regions. This monotonic variation reflects the linear increase in global wall shear stress and volume flow rate with applied pressure gradient. In contrast, the response of $V_w$ to hematocrit is strongly region-dependent, revealing an intricate interplay between cell-free layer (CFL) dynamics, core plug formation, and local geometry.

In both the upper and lower inlets, $V_w$ increases monotonically with $Ht$ across all pressure levels (Fig.~\ref{fg5}, top panels). For instance, at $\Delta P = 20\,\mathrm{mbar}$, $V_w$ in the lower inlet rises from approximately $2.7\,\mathrm{mm\,s^{-1}}$ at $Ht = 5\%$ to $3.5\,\mathrm{mm\,s^{-1}}$ at $Ht = 30\%$. 

This counter-intuitive rise in near-wall velocity at higher hematocrit occurring despite the increase in bulk fluid resistance suggests a strong modulation by CFL dynamics. Higher cell concentrations typically enhance the core-shell structure of the flow, creating a cell-dense central core surrounded by a thin plasma boundary layer. By confining shear gradients primarily to this near-wall region, profile blunting can effectively boost local fluid speeds near the boundary, providing a reasonable interpretation for the observed trend. Because the high-viscosity RBC core moves almost as a rigid plug, wall shear stress is concentrated within the thin cell-free layer. Consequently, the local velocity gradient $\partial V / \partial y$ right at the wall steepens significantly with $Ht$, accelerating particles residing within the $12\,\mu\mathrm{m}$ near-wall band.

The junction exhibits a strikingly different dependency on hematocrit (Fig.~\ref{fg5}, bottom left panel). At high driving pressures ($\Delta P = 15$--$20\,\mathrm{mbar}$), $V_w$ steadily \emph{decreases} as $Ht$ increases, dropping from $\sim 2.8\,\mathrm{mm\,s^{-1}}$ at $Ht = 5\%$ down to $\sim 2.1\,\mathrm{mm\,s^{-1}}$ at $Ht = 30\%$. At lower pressures, $V_w$ peaks around $Ht = 10\%$--$15\%$ before declining.

This localized deceleration stems from the complex hydrodynamics of merging flows at a microvascular confluence. As the two inlet streams converge, streamlines undergo strong curvature and deceleration near the outer corners and apex \cite{doyeux2011,kaliviotis2017, leble2011asymmetry}. At elevated $Ht$, high cell packing in this restricted domain dramatically increases local dissipate losses and effective viscosity. Furthermore, transient cell accumulation and cell-cell collisions in the turning region disrupt the smooth structure of the cell-free layer, dampening local fluid momentum near the wall \cite{bento2019vitro, kim2009cell}.

In the main outlet, $V_w$ reaches the highest absolute magnitudes ($\sim 1.2$ to $5.3\,\mathrm{mm\,s^{-1}}$) owing to the combined flow of both inlet branches (Fig.~\ref{fg5}, bottom right panel). With respect to hematocrit, $V_w$ exhibits a non-linear, biphasic behavior: it increases sharply from $Ht = 5\%$ to $15\%$ and subsequently plateaus or slightly decreases toward $Ht = 30\%$.

This saturation curve reflects two competing mechanisms. Between $Ht = 5\%$ and $15\%$, profile blunting and CFL formation dominate, pushing near-wall velocities upward as seen in the inlets. Beyond $Ht = 15\%$, however, the sharp rise in global hydraulic resistance across the entire downstream network begins to penalize the total volumetric flow rate\cite{pries1996}. This global viscous delay offsets the local velocity enhancement from core blunting, resulting in a plateau of near-wall particle kinematics at physiological hematocrits.

Taken together, these findings demonstrate that rigid particle kinematics near microvascular walls are not uniquely determined by driving pressure, but are locally modulated by the governing branch geometry and hematocrit.

To fill up our analysis of particle dynamics, we evaluate the median centreline velocity, $V_c$ (extracted from particles within the central core region, $d/R \ge 0.85$), across all four zones (see Fig.~\ref{fg4}.a) as a function of reservoir hematocrit ($Ht = 5\%$--$30\%$) and driving pressure ($\Delta P = 5$--$20\,\mathrm{mbar}$) (Fig.~\ref{fg6}).

Across all regions, $V_c$ increases monotonically with the applied pressure gradient $\Delta P$. In the main outlet at $Ht = 10\%$, for instance, $V_c$ increases almost linearly from $\sim 6.0\,\mathrm{mm\,s^{-1}}$ at $\Delta P = 5\,\mathrm{mbar}$ to $\sim 15.0\,\mathrm{mm\,s^{-1}}$ at $20\,\mathrm{mbar}$. Furthermore, the relative magnitudes between branches adhere strictly to mass conservation: $V_c$ in the main outlet ($\sim 12.5$--$15.0\,\mathrm{mm\,s^{-1}}$ at $20\,\mathrm{mbar}$) is roughly double that of either inlet branch ($\sim 6.0$--$7.5\,\mathrm{mm\,s^{-1}}$), reflecting the combined flow discharge entering the main vessel.

In contrast to the near-wall velocity $V_w$ (which increases or plateaus with $Ht$, Fig.~\ref{fg5}), the centreline velocity $V_c$ exhibits a consistent, non-monotonic trend across all four regions: $V_c$ peaks at low hematocrit ($Ht \approx 10\%$) and steadily \emph{decreases} as $Ht$ increases from $10\%$ to $30\%$ (Fig.~\ref{fg6}). At $\Delta P = 20\,\mathrm{mbar}$, for example, $V_c$ in the inlets drops from $\sim 7.5\,\mathrm{mm\,s^{-1}}$ at $Ht = 10\%$ down to $\sim 6.0\,\mathrm{mm\,s^{-1}}$ at $Ht = 30\%$.

This inverse dependency of centreline velocity on hematocrit is governed by two coupled fluid-mechanical mechanisms:

\begin{enumerate}
    \item \textbf{Global viscosity:} As reservoir hematocrit increases, the bulk effective viscosity of the suspension 
rises non-linearly \cite{pries1996,cokelet1980rheology}. Under a fixed hydrostatic pressure drop $\Delta P$, this increased hydraulic resistance penalizes the total volumetric flow rate passing through the network, lowering the mean flow velocity $\langle U \rangle$.
    
    \item \textbf{Velocity profile blunting (plug-flow dynamics):} As $Ht$ increases, enhanced cell-cell interactions and hydrodynamic lift drive RBCs into a dense central core bounded by a thin CFL \cite{fedosov2010,secomb2017, liu2020heterogeneous}. Because the shear is almost entirely concentrated within the low-viscosity CFL, the velocity profile flattens over the channel center. In a standard parabolic flow, the maximum speed at the center is twice the average speed ($V_{\mathrm{max}}/\langle U \rangle = 2.0$). In a flat plug flow, this center speed drops much closer to the average ($1.1$--$1.2$) \cite{bugliarello1963,lima2006}. Therefore, even if the total flow rate stays the same, flattening the profile shifts fluid momentum from the middle toward the edges, naturally lowering $V_c$ while raising $V_w$.
\end{enumerate}

The slight peak in $V_c$ around $Ht = 10\%$ marks a transition in suspension behavior. At $Ht = 5\%$, the cell-free layer is thin and ill-defined, so the flow remains nearly parabolic. As $Ht$ reaches $10\%$, a clear cell-free layer forms at the wall. This layer acts as a low-viscosity lubricant (the Fåhræus--Lindqvist effect), reducing overall flow resistance and briefly boosting fluid speeds across the channel, including $V_c$ \cite{fahraeus1931,gaehtgens1979model}. Beyond $Ht = 10\%$, however, higher cell crowding increases bulk viscosity and flattens the profile, causing $V_c$ to steadily decline.

\begin{figure*}[t]
\centering
\includegraphics[height=6cm]{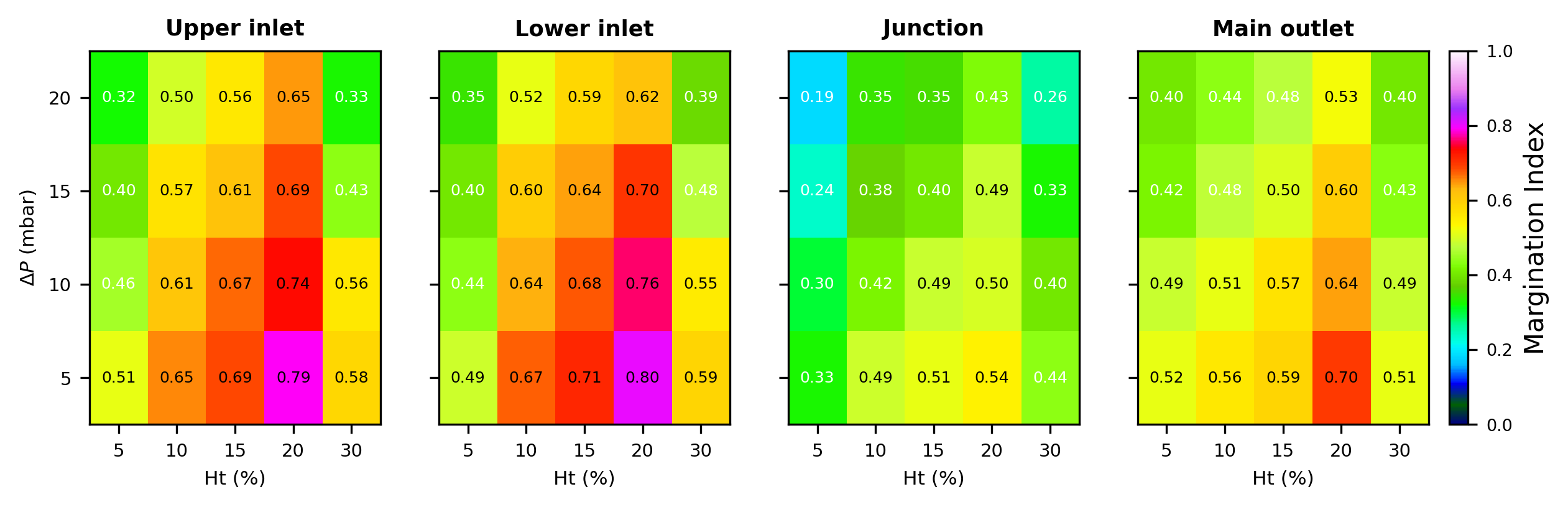}
\caption{Parametric mapping of the Margination Index ($MI$) across the confluent VB1 in the grid ($\Delta P$ $\times$ $Ht$)}
 \label{fg7}
\end{figure*}

Unlike $V_w$, which exhibited local anomalies at the junction due to streamline turning and wall disruption, $V_c(Ht)$ displays remarkably uniform behavior across all four regions. This indicates that core kinematics are dictated primarily by global suspension rheology and network resistance rather than local bifurcation geometry.

\begin{figure*}[t]
\centering
\includegraphics[height=12cm]{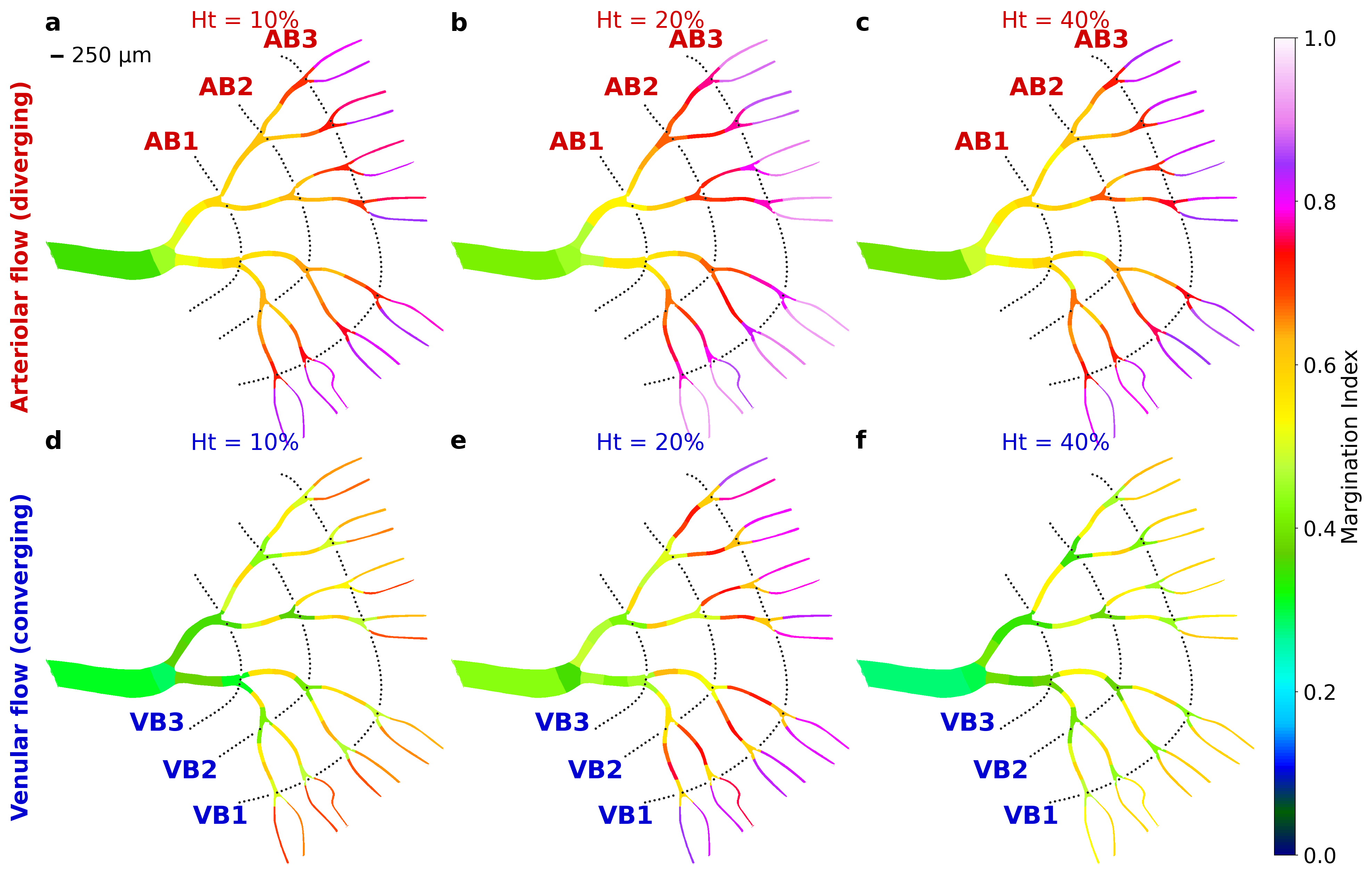}
\caption{Margination index map in the vascular network. Colour is the margination index $MI$.  Branch orders are labelled AB1--AB3 and VB1--VB3, flow is left to right in (\textbf{a}--\textbf{c}) and right to left in (\textbf{d}--\textbf{f}), the dotted arcs delimit the branch groups of successive orders and the scale bar is $250 um$.  Only the $1 \%$ suspension of rigid tracer particles is imaged, so $MI$ describes the spatial distribution of the tracers and not that of the red cells; $Ht$ is the reservoir concentration of the red-cell suspension prepared in the Eppendorf tube and loaded in the reservoir, not the hematocrit inside the channel.}
 \label{fg8}
\end{figure*}

A crucial point, combining the responses of $V_c$ (Fig.~\ref{fg6}) and $V_w$ (Fig.~\ref{fg5}) reveals that the velocity ratio $V_c / V_w$ drops sharply from $\sim 3.0$--$4.0$ at $Ht = 5\%$ down to $\sim 1.5$--$2.0$ at $Ht = 30\%$. This dramatic reduction in velocity contrast confirms a severe flattening of the core velocity profile, creating the steep near-wall shear gradient that physically drives rigid particle margination toward the vessel boundary.

The velocity measurements above show how particles move in blood flow, but not where they end up. To address this, we measured the Margination Index ($MI$) in the upper inlet, lower inlet, junction, and main outlet of the confluent unit VB1, varying the reservoir hematocrit from $5\%$ to $30\%$ and the driving pressure from $5$ to $20\,\mathrm{mbar}$
(Fig.~\ref{fg7}).

We define the local Margination Index as the ratio of the number of particle trajectories within the near-wall region ($d_{\mathrm{wall}} \le 12\,\mu\mathrm{m}$) to the total number of unique trajectories across the entire channel width in that region:
\begin{equation}
MI = \frac{N_{\mathrm{wall}}}{N_{\mathrm{total}}}
\end{equation}

We specifically adopted a trajectory-based (Lagrangian) metric to avoid a major artifact present in frame-by-frame (Eulerian) spatial counting. The velocity profile (Figs.~\ref{fg4}--\ref{fg6}) creates a large speed difference between the centerline ($V_c \approx
6.0$--$15.0\,\mathrm{mm\,s^{-1}}$) and the cell-free layer ($V_w \approx 1.0$--$3.5\,\mathrm{mm\,s^{-1}}$). If counted frame by frame, slow-moving near-wall particles are detected repeatedly over multiple frames, which artificially inflates the measured wall concentration by as much as $300\%$--$400\%$. Tracking continuous trajectories using Trackpy ensures that every passing particle is counted only once, regardless of its local velocity. This turns spatial tracking data
into a true particle mass flux fraction that is unaffected by particle velocity variation along lateral position, independent of frame rate, and strictly bounded between $0$ (complete exclusion from the wall) and $1$ (complete wall accumulation).

Across all four region heatmaps (Fig.~\ref{fg7}), $MI$ exhibits a distinct, non-monotonic trend with respect to hematocrit, peaking consistently at an intermediate concentration of $Ht = 20\%$. In the lower inlet at $\Delta P = 5\,\mathrm{mbar}$, for example, $MI$ rises sharply from $0.49$ at $Ht = 5\%$ to a maximum of $0.80$ at $Ht = 20\%$, before declining to $0.59$ at $Ht = 30\%$.

This behavior directly reflects the kinematic mechanisms established in the preceding section:
\begin{enumerate}
    \item \textbf{Dilute-to-moderate regime ($Ht = 5\% \to 20\%$):} As red blood cell concentration increases in this range, collisions between cells within the channel core become much more frequent. Highly deformable RBCs naturally migrate toward the channel center due to hydrodynamic lift, building a dense central plug surrounded by a thin cell-free layer near the wall \cite{zhao2012shear, iss2019self, chebbi2019two}. This crowded core physically squeezes the rigid, non-deformable tracer particles outward through volume exclusion and cell-particle collisions. At the same time, shear gradients concentrate strongly within the near-wall layer—evidenced by the drop in the $V_c/V_w$ ratio from ${\sim}4$ down to ${\sim}2$—effectively pushing tracers out of the core and trapping them along the vessel wall \cite{kumar2012mechanism, grandchamp2013lift}.
    
    \item \textbf{Dense regime ($Ht = 20\% \to 30\%$):} Beyond $Ht = 20\%$, further cell crowding actually suppresses particle margination. As the cell concentration approaches physiological levels, dense RBC packing narrows the cell-free layer and noticeably increases the bulk viscosity of the suspension~\cite{pries1996, cokelet1980rheology}. The tightly packed RBC core acts as a physical barrier that restricts tracer movement, while higher fluid viscosity dampens cell-cell collisions and lateral fluctuations. Consequently, peak particle margination occurs at an intermediate hematocrit of $Ht \approx 20\%$, reflecting a clear trade-off between cell-driven volume exclusion at moderate densities and viscous suppression under heavy cell crowding.
\end{enumerate}

Across all regions and hematocrits, increasing the driving pressure $\Delta P$ from $5$ to $20\,\mathrm{mbar}$ systematically decreases $MI$. In the upper inlet at $Ht = 20\%$, $MI$ drops monotonically from $0.79$ at $5\,\mathrm{mbar}$ down to $0.65$ at $20\,\mathrm{mbar}$. 

This suppression is driven by shear-induced changes in red blood cell mechanics. Higher driving pressures elevate local wall shear stress ($\tau_w \propto \Delta P$), which increases RBC elongation and Tank-Treading motion~\cite{secomb2017}. Highly deformed RBCs experience stronger wall-directed hydrodynamic lift forces, causing the RBC core to become more compact and well-defined. Additionally, elevated axial flow velocity ($\langle U \rangle$) drastically reduces particle residence time within the branch segment, giving rigid tracers less cumulative time to undergo lateral shear-induced migration before being swept downstream into the next network stage.

Comparing the four panels of Fig.~\ref{fg7} uncovers a profound influence of local branch topology on particle transport. While the upper and lower inlets demonstrate strong, robust margination (peaking at $MI = 0.79$--$0.80$), $MI$ drops dramatically upon entering the junction zone, reaching absolute minimum values ($MI = 0.19$--$0.54$). Downstream in the main outlet, $MI$ undergoes a partial recovery ($MI = 0.40$--$0.70$), yet remains below the levels observed in the supplying inlet branches.

This localized loss of margination at the confluence is directly coupled to the flow kinematics observed in Fig.~\ref{fg4}c. As the two inlet streams converge, streamlines undergo strong spatial curvature, momentum redistribution, and transient deceleration near the junction apex. The merging of two distinct cell-free layers forces near-wall fluid to turn into the central channel core. This secondary transverse flow breaks up the coherent core-shell structure of the suspension, entraining wall-bounded rigid particles back into the central core stream. 

Our experimental observation of this junction-induced demargination provides direct physical confirmation of the mesoscale numerical predictions by ~\cite{bacher2018antimargination}, who described the ``antimargination'' of microparticles and platelets near vascular bifurcations and confluences. The junction acts as a hydrodynamic ``reset point'' within the microvascular network, scrambling the lateral spatial distribution accumulated in upstream branches. As the merged suspension flows into the main outlet, shear-induced lateral migration gradually re-establishes particle margination, explaining the downstream recovery of $MI$ toward the outlet exit.

To synthesize the network-wide transport of rigid tracer particles, we map the local Margination Index ($MI$) across the complete microvascular architecture for reservoir hematocrits from $Ht = 10\%$ to $40\%$ under both diverging (arteriolar, Fig.~\ref{fg8}a-c) and converging (venular, Fig.~\ref{fg8}d-f) flow conditions. Before interpreting these spatial maps, it is essential to justify our choice of calculating $MI$ as the ratio of trajectory counts near the wall to the total trajectory count ($MI = N_{\mathrm{wall}}/N_{\mathrm{total}}$) rather than using instantaneous, frame-by-frame spatial concentrations. In microvascular flows, particles residing within the cell-free layer near the wall move substantially slower than those in the core due to the steep velocity gradient ($u_{\mathrm{wall}} \ll u_{\mathrm{core}}$). Standard Eulerian frame-based counts artificially over-represent slow wall-bound particles simply because they persist across a greater number of imaging frames. By linking frame-by-frame detections into continuous Lagrangian trajectories, each particle passage is counted exactly once regardless of its speed. This trajectory-count formulation eliminates residence-time bias, provides resilience against transient optical occlusions in dense blood flows, and yields a true kinematic flux fraction that ranges strictly from $0$ (complete wall exclusion) to $1$ (complete margination).

In the arteriolar network (Fig.~\ref{fg8}a--c), where flow diverges from left to right, $MI$ exhibits a clear, monotonic increase along the successive branch orders from AB1 to AB3. In the parent supply vessel (AB1), $MI$ remains relatively low ($0.3$--$0.5$), indicating that particles are still distributed across both the core and peripheral zones. As the flow splits into higher-order daughter branches (AB2 and AB3), $MI$ steadily rises, reaching near-unity values in the narrowest terminal vessels. This monotonic enhancement is driven by the interplay of increasing vessel confinement and repeated plasma skimming at diverging bifurcations. Because marginated particles travel preferentially in the low-viscosity cell-free layer along the walls, flow division at each bifurcation continuously channels this particle-enriched wall layer into the smaller daughter branches, progressively stripping tracers out of the core and amplifying $MI$ at each downstream branching stage \cite{pries1996,doyeux2011}.

Conversely, the venular network (Fig.~\ref{fg8}d--f), where flow converges from right to left (VB3 to VB1), displays a markedly different and non-monotonic spatial behavior. Rather than maintaining a simple continuous trend, $MI$ drops significantly upon reaching each venular confluence before recovering slightly further downstream. The junctions effectively act as ``reset points'' for particle margination. As two converging streams meet at a venular bifurcation, the merging fluid layers undergo strong spatial turning, local deceleration, and secondary transverse mixing \cite{kaliviotis2017}. This hydrodynamic disturbance breaks up the coherent cell-free layer and redistributes fluid from the core toward the walls, momentarily mixing the marginated particles back into the main core stream and resetting $MI$ to a lower baseline. Downstream of the confluence, as the flow re-establishes its aligned structure, shear-induced lateral forces begin to push particles back toward the walls, causing $MI$ to increase slightly before encountering the next downstream junction.

Across the entire network, the response of $MI$ to changing red blood cell concentration is distinctly non-monotonic with respect to hematocrit. As $Ht$ increases from $10\%$ to $20\%$, $MI$ increases significantly across all branch orders, reaching its maximum overall values at $Ht = 20\%$. In this dilute-to-moderate regime, increasing cell packing enhances red blood cell collisions within the central core, generating intense shear-induced diffusion and steric exclusion that drive rigid, non-deformable particles outward into the lower-resistance cell-free layer. However, when $Ht$ is further increased from $20\%$ to $40\%$, $MI$ systematically decreases across the network. At physiological concentrations ($Ht = 40\%$), the extreme crowding of red blood cells squeezes the effective volume of the cell-free layer and increases bulk suspension viscosity. This high cell density dampens the amplitude of lateral cell fluctuations, while the elevated hydraulic resistance suppresses local flow shear, thereby reducing the net hydrodynamic lift that promotes particle margination \cite{grandchamp2013lift,secomb2017}. Consequently, optimal particle margination across both arteriolar and venular networks occurs at an intermediate hematocrit ($Ht \approx 20\%$), highlighting a delicate balance between core-driven steric expulsion and high-density viscous suppression.

\section{Conclusion and futur outlook}

In this study, we developed a low-cost biomimetic microfluidic platform featuring rounded cross-sections and a connected diverging--converging topology to investigate the margination of rigid particles in red blood cell suspensions across a microvascular-like network.  By combining tunable multispectral illumination with YOLO-based automated particle detection and Lagrangian trajectory tracking, we quantified local particle kinematics and margination indices across successive branch orders under varying hematocrit and driving pressure conditions.

Our results demonstrate that rigid particle margination is governed by a delicate interplay among local branch geometry, suspension hematocrit, and flow history.  In diverging arteriolar networks, the margination index increases monotonically from parent to terminal branches, driven by repeated plasma skimming and the progressive channeling of the particle-enriched cell-free layer into smaller daughter vessels. In contrast, converging venular confluences act as hydrodynamic reset points where streamline curvature and transverse mixing disrupt the cell-free layer, temporarily redistributing marginated particles back into the core. This localized demargination is consistent with the antimargination of microparticles and platelets in the vicinity of branching vessels reported in \cite{bacher2018antimargination}, who showed through mesoscale simulations that bifurcation-induced cross-streamline migration can reverse the lateral drift accumulated in straight vessel segments. The velocity analysis further revealed that the ratio of centreline to near-wall particle velocity drops sharply from ${\sim}3$--$4$ at $Ht = 5\,\%$ to ${\sim}1.5$--$2.0$ at $Ht = 30\,\%$, confirming the profile flattening that provides the physical mechanism for shear-induced lateral migration.  Across the entire network, margination is optimal at an intermediate hematocrit of approximately $20\,\%$, reflecting the competition between core-driven steric expulsion at moderate cell concentrations and viscous suppression of lateral fluctuations at physiological levels.

These findings have direct implications for the design of particulate
drug carriers and for understanding the hemodynamic distribution of
circulating cells and platelets \textit{in~vivo}.  The observation that venular confluences reset margination suggests that the spatial
distribution of marginated particles---and hence their probability of
interacting with the vessel wall---cannot be predicted from single-channel studies alone but requires consideration of the full network topology.

Several promising directions emerge from this work.  First, the rigid
spherical particles used here serve as a simplified model for certain
circulating cells, but real biological particles exhibit more complex
mechanical behaviour.  Monocytes, for instance, behave as relatively
rigid particles under low shear conditions yet can deform under elevated shear stress and undergo activation that alters their surface adhesion properties and effective stiffness \cite{sung1988leukocyte,khismatullin2006three}.  Extending
the present platform to study monocyte margination would bridge the gap between idealised rigid tracers and physiologically relevant white blood cell dynamics, particularly in the context of inflammatory recruitment where shear-dependent activation plays a critical role.  Second, the current PDMS-based channels provide rigid, non-deformable walls, whereas real microvessels are lined with a compliant endothelial cell layer that actively responds to hemodynamic forces.  Incorporating a cultured endothelium within the microvascular network would enable a more faithful mimicking of the \textit{in~vivo} microvasculature, accounting for wall deformability, glycocalyx-mediated mechanotransduction, and the release of vasoactive signalling molecules such as nitric oxide and ATP \cite{zeng2014adaptive,popel2005microcirculation}.  Such a
biologically functionalized network would allow to
investigate not only margination but also the critical subsequent step
of cell adhesion---the receptor--ligand-mediated binding of marginated
leukocytes or drug carriers to the endothelial surface under
physiological flow conditions \cite{springer1997traffic,decuzzi2010modulating, decuzzi2009intravascular}. Understanding the transition from margination to adhesion in a realistic network geometry is essential for predicting the \textit{in~vivo} efficacy of targeted drug delivery systems and for elucidating the early stages of inflammatory cascades in the microcirculation.

\section*{Ethical statement}
The project was approved by the agreement between partners CINaM and EFS French Establishment for Blood Research (EFS, No: SPV 287,951).

\section*{Conflicts of interest}
The authors have no conflicts to disclose.

\section*{Data availability}

The data that support the findings of this study are available from the corresponding author upon reasonable request.

\section*{Acknowledgements}

This work was supported through the AAP-Margination by CNES (National Centre for Space Studies). M.A. was supported by the Turing Center for Living Systems (CENTURI), funded by France 2030, the French Government programme managed by the French National Research Agency (ANR-16-CONV-0001), and by the Excellence Initiative of Aix-Marseille University - AMIDEX. This work was granted access to HPC resources from CINES under the allocation A0190316914 made by GENCI.


\bibliography{rsc} 
\bibliographystyle{rsc} 
\end{document}